\documentclass{article}

\usepackage[main,final]{neurips_2026}
\makeatletter
\renewcommand{\@noticestring}{}
\makeatother

\usepackage[utf8]{inputenc} 
\usepackage[T1]{fontenc}    
\usepackage{url}            
\usepackage{booktabs}       
\usepackage{amsfonts}       
\usepackage{nicefrac}       
\usepackage{microtype}      
\usepackage{xcolor}    
\usepackage{amsmath}
\usepackage{inconsolata}
\usepackage{enumitem}
\usepackage[flushmargin]{footmisc}
\usepackage{amsmath}

\newcommand{\PrModel}[1]{%
    \Pr\nolimits_{\scriptscriptstyle\text{\normalfont #1}}%
}

\newcommand{\PrQL}{\PrModel{QL}}
\newcommand{\PrM}{\Pr\nolimits_M}
\newcommand{\PrRMone}{\PrModel{RM1}}
\newcommand{\PrRMthree}{\PrModel{RM3}}

\newcommand{\PrtQL}{\PrModel{tQL}}
\newcommand{\PrRMoneTQL}{\PrModel{RM1-tQL}}
\newcommand{\PrRMthreeTQL}{\PrModel{RM3-tQL}}

\newcommand{\FQ}{\mathcal{F}_Q}
\newcommand{\countof}[2]{\operatorname{count}(#1,#2)}

\newcommand{\tableformat}{%
  \fontsize{8}{9.5}\selectfont
  \setlength{\tabcolsep}{2pt}%
  \renewcommand{\arraystretch}{1.08}%
}
\newcounter{headlinerow}

\newcommand{\dashedmidrule}{%
  \noalign{%
    \vskip\aboverulesep
    \hbox to \linewidth{%
      \rule{3pt}{0.4pt}\kern1pt%
      \xleaders\hbox{\kern1pt\rule{3pt}{0.4pt}\kern1pt}\hfill
      \kern1pt\rule{3pt}{0.4pt}%
    }%
    \vskip\belowrulesep
  }%
}

\title{Query Likelihood, Three Decades Later}

\author{Nour Jedidi \quad Sahel Sharifymoghaddam \quad Lingwei Gu \quad Jimmy Lin\\[1ex]
David R. Cheriton School of Computer Science\\
University of Waterloo
}

\begin{document}

\maketitle

\begin{abstract}

Nearly three decades ago, Ponte and Croft proposed a language modeling approach to information retrieval where relevance was reinterpreted in terms of query generation probabilities.
At the core of their approach was the estimation of \emph{query likelihood}: the probability $\Pr(Q \mid D)$ that a language model (LM) estimated from a document $D$ would ``generate'' the observed query $Q$.
While language models have advanced considerably since Ponte and Croft's work, the field has largely moved away from this approach.
In this paper, we revisit query likelihood, asking a simple question:\ \emph{How effective is query likelihood when estimated with modern transformer LMs?}
To stay true to the unsupervised nature of Ponte and Croft's original approach, we use a ``pure'' LM that has undergone only next-token pre-training on unstructured text.
To this end, we introduce transformer Query Likelihood (tQL), which estimates query likelihood directly using a decoder-only transformer LM pre-trained entirely \emph{from scratch}.
We apply tQL as a component within relevance-based LMs (i.e., RM1 and RM3) and 
as a standalone query likelihood reranker, two ``classic'' language modeling approaches in information retrieval where estimating $\Pr(Q \mid D)$ plays a central role.  
Using a ``pure'' transformer LM with just 0.6B parameters, we show that tQL can (1) substantially improve the estimation of relevance-based LMs and (2) serve as an effective \emph{unsupervised} pointwise reranker.
Taken together, our findings demonstrate that advances in language modeling have indeed led to substantial improvements in query likelihood estimation.
\end{abstract}

\section{Introduction}

Language modeling approaches have a long history in information retrieval, dating back to the late 1990s, when \citet{10.1145/290941.291008} proposed ranking documents by their \emph{query likelihood}, $\Pr(Q \mid D)$, i.e., the probability that a language model (LM) estimated from a document $D$ would ``generate'' the observed query $Q$. 
In doing so, they reinterpreted relevance in terms of query generation probabilities, under the assumption that document relevance increases monotonically with $\Pr(Q \mid D)$~\citep{10.1145/312624.312681}.
Relevance-based LMs~\citep{10.1145/383952.383972}, such as RM1 and RM3~\citep{abdul2004umass}, further built on this idea, leveraging $\Pr(Q \mid D)$ to weight the contributions of top-ranked documents from an initial retrieval when estimating a probability distribution over words in relevant documents.

Fast forward to today, transformer-based LMs have become foundational to modern information retrieval systems, underpinning dense retrieval, neural reranking, and query and document expansion.\footnote{In this paper, unless otherwise specified, when we discuss transformer LMs, we are referring to \emph{decoder-only} LMs pre-trained on large corpora of unstructured text using a causal next-token prediction objective.}
Yet despite the widespread adoption of language models, the information retrieval community has largely moved away from ranking documents via query likelihood.
Instead, first-stage retrieval has become dominated by sparse ``bag-of-words'' approaches like BM25 or methods that match queries and documents based on learned dense representations~\citep{lin2022proposed}. 

In this paper, we revisit the idea of query likelihood, taking advantage of nearly three decades of improvements in language modeling.
Whereas earlier approaches estimated this probability using unigram document LMs~\citep{10.1145/290941.291008} or statistical translation models~\citep{10.1145/312624.312681}, our proposed method, transformer Query Likelihood (tQL), estimates $\Pr(Q \mid D)$ directly with a pre-trained transformer LM.
At the heart of tQL is a simple question: \emph{How effective is query likelihood when estimated with modern transformer LMs?}

Answering this question fairly requires staying true to the \emph{unsupervised} nature of the original language modeling approaches to information retrieval.
As such, the key ingredient is the use of a ``pure'' transformer LM that has undergone \emph{only} unsupervised next-token pre-training, without subsequent mid-training or post-training stages that may introduce additional supervision.
To achieve this, we make use of the Gaggle LMs introduced in Project Greenhouse~\citep{lin2026project}, which were pre-trained entirely \emph{from scratch} and are ``fully open'' across their training data, code, configurations, and model checkpoints. 
With Gaggle, we can build tQL on a ``pure'' LM whose training we control end to end.\footnote{On Hugging Face, many open-weight models (e.g., Qwen) are labeled as ``base'' models; however, because their training data and procedures are often undisclosed, one cannot be certain they are ``pure'' next-token LMs.}

This shift in the underlying language modeling approach---from unigram document LMs to transformer LMs---also changes how we interpret query likelihood.
In the original approach, query likelihood estimates the probability that we would randomly draw the query terms from a language model estimated from $D$.
With tQL, we no longer have one language model per document, but instead a single, general-purpose pre-trained transformer LM.
As such, query likelihood instead captures how likely $Q$ is to follow as a ``natural'' continuation of $D$, given a prompt that frames the relationship between $D$ and $Q$ that we wish to score.
Intuitively, we view this as the probability that a language model, after having ``read'' $D$, would draw on its understanding of the document's \emph{content} to formulate $Q$ as a query for retrieving $D$.

We apply tQL as the component in RM1 and RM3 that estimates $\Pr(Q \mid D)$ and as a standalone \emph{pointwise reranker}, where we rerank documents returned by a first-stage retriever directly via query likelihood.
The central insights from our experiments include:\

\begin{itemize}[leftmargin=15pt]
    \item \textbf{tQL substantially improves the estimation of relevance-based LMs:} Our experiments demonstrate that simply using tQL to weight feedback documents in lieu of ``classic'' unigram LMs substantially improves retrieval effectiveness, boosting average nDCG@10 across all four combinations of first-stage retriever (BM25 or QL) and relevance model (RM1 or RM3). 
    Interestingly, when tQL is used to weight feedback documents in RM3, larger backbones are not consistently more effective than their smaller counterparts. 
    Even backbones that achieve higher scores on pre-training benchmarks~\citep{lin2026project} yield only modest gains in RM3 effectiveness.
    \item \textbf{tQL makes relevance-based LMs less reliant on query interpolation:}
     A common way to improve the effectiveness of RM1 is to interpolate it with a language model estimated from the original query, yielding RM3.
     We find that when estimating relevance-based LMs with tQL, interpolation offers little additional benefit, as the RM1 approach is effective ``as is.''
    This indicates that RM3's interpolation largely compensates for the limitations of classic unigram LMs, and stronger query likelihood estimates enabled by transformer LMs can better capture the distribution of terms in relevant documents directly.
    \item \textbf{tQL is an effective unsupervised pointwise reranker:} Our results establish that as a standalone pointwise reranker, tQL substantially improves effectiveness compared to both the original query likelihood model and a BM25 first-stage retriever. It is worth noting that, as this reranking setting evaluates tQL in isolation, these gains demonstrate that nearly three decades of advances in LM techniques have in fact improved query likelihood estimation.
\end{itemize}

Perhaps most interestingly, tQL achieves strong effectiveness using only a small, 0.6B-parameter pre-trained LM that did not undergo any subsequent mid-training, post-training, or task-specific fine-tuning.
Looking ahead, we hope our findings spark renewed interest in language modeling approaches to information retrieval---this time taking advantage of nearly three decades of improvements in language models! 

\section{Preliminaries} 

In this section, we review two popular language modeling approaches for information retrieval: query likelihood~\citep{10.1145/290941.291008} and  relevance-based LMs~\citep{10.1145/383952.383972}.

\subsection{Query Likelihood Models}
\label{sec:ql}

Based on the formulation of \citet{10.1145/312624.312681},
the goal of a retrieval system is to rank each document $D$ by how likely it is given the query $Q$, i.e., in decreasing order of $\Pr(D \mid Q)$.
Using Bayes' rule, we can simplify $\Pr(D \mid Q)$ as follows:

\begin{equation}
    \Pr(D \mid Q)
    = \frac{\Pr(Q \mid D)\,\Pr(D)}{\Pr(Q)}.
    \label{eq:retrieval}
\end{equation}

For a given query, $\Pr(Q)$ is the same across all documents and thus can be ignored for ranking. 
Furthermore, it is common in the literature to assume a uniform document prior~\citep{10.1145/312624.312681}, in which case $\Pr(D)$ is also constant across documents. 
Under this assumption, $\Pr(D \mid Q) \propto \Pr(Q \mid D)$, and thus we can rank documents by their \emph{query likelihood}, $\Pr(Q \mid D)$. 

Why might ranking documents by $\Pr(Q \mid D)$ work? The answer comes down to how users might generate queries. 
In the original query likelihood formulation,  \cite{10.1145/290941.291008} hypothesized that when users formulate a query, they have some idea of what a relevant document might ``look like'' and they use that ``imagined'' relevant document in order to sample terms for the query they pass to the retrieval system.  
In the ``statistical translation'' view of information retrieval posed by \cite{10.1145/312624.312681}, they assume that the user first ``imagines'' an ideal \emph{document fragment}, and then selects a set of keywords from this document fragment to generate a query. 
Regardless of interpretation, query likelihood can be viewed as leveraging this sort of intuition to rank documents: For a document $D$, what is the probability that the user would have generated $Q$ after imagining this document? This is achieved by  estimating the probability that a language model estimated from the document, $M_D$, would ``generate'' the query the user wrote. 

Using a count-based unigram LM, query likelihood is computed as the product of the individual query term probabilities~\citep{10.1145/312624.312681}:

\begin{equation}
    \PrQL(Q \mid D)
    = \prod_{q \in Q} \PrQL(q \mid M_D).
    \label{eq:ql}
\end{equation}

In practice, how is $\PrQL(q \mid M_D)$ computed?  
In the Anserini~\citep{yang2017anserini} implementation of query likelihood, $\PrQL(q \mid M_D)$ is computed based on the relative frequency of each query term $q$ in $D$, and is further smoothed using Dirichlet smoothing~\citep{10.1145/984321.984322}:

\begin{equation}
    \PrQL(q \mid M_D)
    = \frac{\countof{q}{D}
      + \mu \left(
        \frac{\countof{q}{C}+1}{|C|+1}
      \right)}
      {|D|+\mu},
    \label{eq:query_likelihood_practice}
\end{equation}

\noindent where $C$ denotes the document collection and $\mu$ controls how much weight is given to the collection term frequencies. 
Intuitively, based on this equation, we can think of the document as a ``bag of words'' and each query term $q$ as a random draw from that bag, with smoothing allowing us to draw terms from the collection as well. 
Using this interpretation, $\PrQL(Q \mid D)$ can be viewed as measuring how likely those random draws from the document's ``bag of words'' are to produce the observed set of query terms. 
As we will show in Section \ref{sec:tql}, this interpretation changes when using modern transformer LMs. 

\subsection{Relevance-Based Language Models}
\label{sec:rm}

Rather than directly estimating $\Pr(Q \mid D)$, 
relevance-based LMs~\citep{10.1145/383952.383972}, also known as relevance models, took a different approach, focusing instead on the estimation of $\Pr(w \mid R)$, i.e.,  the probability of observing a word $w$ in a document relevant to the query. 
As we will show, when estimating $\Pr(w \mid R)$, we end up at a formulation which relies on estimating $\Pr(Q \mid D)$.  

The key challenge that \citet{10.1145/383952.383972} needed to solve was estimating $\Pr(w \mid R)$ in the absence of relevance labels. 
To address this challenge, they assumed that both the query and its relevant documents are random samples from the same unknown language model $R$.
Using this assumption, they then demonstrated how to leverage the fact that
$Q$ is a random sample from $R$ to estimate $\Pr(w \mid R)$.
The intuition behind this is perhaps best described
by the authors themselves:

\begin{quote}
Let $Q = q_1 \ldots q_k$. Suppose we play the following game.
We have an unknown process $R$, a black box, from which we can
repeatedly sample words. After sampling $k$ times we observe the
words $q_1 \ldots q_k$. What is the probability that the next word
we pull out of $R$ will be $w$? The only information we have is
that we just observed $q_1 \ldots q_k$, so our best bet is to
relate the probability of $w$ to the conditional probability of
observing $w$ given that we just observed $q_1 \ldots q_k$:
\[
    \Pr(w \mid R) \approx \Pr(w \mid q_1 \ldots q_k)
\]
\end{quote}

\paragraph{RM1.} How do we estimate $\Pr(w \mid Q = q_1 \ldots q_k)$?
In RM1, they did so by computing the joint probability of observing  $w$ together with $Q$ across different document LMs.
Ideally, this would involve considering all documents in the collection. 
However, as this is computationally expensive, only the language
models of feedback documents $D \in \mathcal{F}_Q$ are
considered, where $\mathcal{F}_Q$ denotes the top-ranked
documents retrieved using query likelihood, $\PrQL(Q \mid D)$.
With this, we can express the RM1 estimate as follows~\citep{abdul2004umass}:

\begin{equation}
    \PrRMone(w \mid R)
    = \sum_{D \in \FQ}
      \Pr(w \mid M_D)\,
      \frac{\PrQL(Q \mid M_D)}
           {\sum_{D' \in \FQ} \PrQL(Q \mid M_{D'})},
    \label{eq:RM1}
\end{equation}

where  $w$ ranges over all words appearing across $D \in \mathcal{F}_Q$ and 
$\sum_{D' \in \FQ} \PrQL(Q \mid M_{D'})$ denotes the sum of the probabilities assigned to the query by all feedback document models.
We refer the curious reader to \cite{10.1145/383952.383972} for the exact details on how this equation was derived. 

Estimating $\PrQL(Q \mid M_D)$ follows Equations \ref{eq:ql} and \ref{eq:query_likelihood_practice}. $\Pr(w \mid M_D)$ is computed as follows:\

\begin{equation}
    \Pr(w \mid M_D)
    = \frac{\countof{w}{D}}{|D|}.
    \label{eq:word_prob}
\end{equation}

\paragraph{RM3.} 
The most widely used variant of the relevance model is RM3, which linearly interpolates RM1 with a unigram LM $M_Q$ estimated from the original query $Q$.

\begin{equation}
    \PrRMthree(w \mid R)
    = \lambda\,\Pr(w \mid M_Q)
    + (1-\lambda)\,\PrRMone(w \mid R),
    \label{eq:RM3}
\end{equation}

where $\lambda \in [0,1]$ is the weight assigned to $M_Q$. 
$\Pr(w \mid M_Q)$ is estimated as follows:

\begin{equation}
    \Pr(w \mid M_Q)
    = \frac{\countof{w}{Q}}{|Q|}.
    \label{eq:query-model}
\end{equation}

The motivation behind RM3 was to mix the original query information back in:\ RM1 only uses the original query to weight the feedback documents but relies on those weighted documents to determine how much
weight each term receives in the expanded query. 
In this sense, RM1 ``throws away'' the original query~\citep{abdul2004umass}, and it is possible that terms from the original query will end up with little weight. 
While RM1 has a principled mathematical derivation, RM3 adds
a simple and practical fix by mixing the original query model back in with weight $\lambda$. 
As we will show empirically in Section~\ref{sec:results}, RM1 generally degrades retrieval relative to first-stage query likelihood in our experiments, while RM3 can provide a more general boost across datasets. 

\paragraph{Aside on BM25 + RM3.}
One implementation of relevance models in the recent literature---popularized by the Anserini toolkit---uses BM25 and is commonly denoted by BM25 + RM3.
BM25 + RM3 utilizes BM25 to both retrieve the feedback documents $\mathcal{F}_Q$ and weight their contributions.
While this approach has been shown to be empirically effective, it is worth noting that BM25 scores do not directly estimate query likelihood, $\PrQL(Q \mid D)$.
As such, weighting the contributions of feedback documents using their BM25 scores does not follow from the original probabilistic derivation of the relevance model discussed above.

\section{Transformer Query Likelihood}

We begin by describing how the estimation of query likelihood, i.e., $\Pr(Q \mid D)$, changes when using pre-trained transformer LMs instead of count-based unigram LMs. 
As a reminder, with count-based unigram LMs, $\PrQL(Q \mid D)$ captures the probability that we would randomly draw this sequence of query terms given a language model ``learned'' from $D$. 
With pre-trained transformer LMs, the language model is now ``learned'' over a (usually large) corpus of unstructured text using a \emph{causal} objective, where it estimates a probability distribution of the next token in a sequence given the preceding tokens. 
As such, $\Pr(Q \mid D)$ captures how naturally $Q$ follows after the language model ``reads'' $D$.

There are three considerations when estimating query likelihood with transformer LMs. As transformer LMs generate \emph{tokens} and not words,  we use $q_t$ to distinguish them from $q$, which denotes a query term.

\begin{enumerate}[leftmargin=*]
    \item We no longer have one language model \emph{per document}, but
    instead a single, general-purpose language model, $M$, that is applied to all documents. 
    Under this formulation, the document and $M$ are no longer one and the same, and $M$ is instead conditioned on the document ``as context''  when estimating query likelihood.

    \item As $M$ is pre-trained using a causal objective, the probability of each query token $q_t$ depends not only on the document but also on the past query tokens $q_{<t}$. 
    This relaxes the query term independence assumption of the original approach.

    \item Furthermore, given this causal objective, naively appending the query to the
    document causes $M$ to score its likelihood as a literal continuation, leaving the relationship between the document and the query implicit. 
    A prompt $I$ is therefore used to specify the relationship we wish to score between the input text and its continuation (in this case, the document and the query, respectively).
\end{enumerate}

\subsection{tQL}
\label{sec:tql}

Putting everything together, we reinterpret $\Pr(Q \mid D)$ as the probability that $Q$ follows as a ``natural'' continuation of $D$, given a prompt $I$ that frames the relationship we wish
to score between $D$ and $Q$.
Using a transformer LM, denoted by $M$, we estimate
this probability as follows:

\begin{equation}
    \Pr(Q \mid D)
    \approx \PrtQL(Q \mid D, I; M)
    \stackrel{\text{def}}{=}
    \prod_{t=1}^{|Q|}
      \PrM(q_t \mid D, I, q_{<t}).
    \label{eq:tql}
\end{equation}

To calculate this likelihood in practice, we pass the document, the prompt, and the query through $M$ in a single forward pass and compute the sum of the log probabilities assigned to the query tokens.

If we assume a model of query generation like those outlined in Section~\ref{sec:ql}, the document tQL ``reads'' (i.e., takes as context) could be interpreted as the relevant document the user ``imagined.'' 
Under this interpretation, the tQL score serves as a proxy for how likely that user would have been to pose the given query if they had imagined this document. 
The key difference between this interpretation and those of \cite{10.1145/290941.291008} and \cite{10.1145/312624.312681} lies in how we model query generation. 
In the earlier formulations, the user is assumed to select query terms \emph{independently} based on their imagined document. 
With pre-trained transformer LMs, thanks to their language understanding capabilities, we can further model the case in which a user formulates their query based on their understanding of the \emph{content} of the imagined document, going beyond the assumption that the user simply selects key terms independently.
In short: we interpret tQL as capturing the probability that a language model, after having ``read'' $D$, would draw on its understanding of the document's \emph{content} to formulate $Q$ as a query for retrieving $D$.

Equation~\ref{eq:tql} can be used in two ways.
First, it can be used directly to weight feedback documents in RM1 in lieu of $\PrQL(Q \mid M_D)$.
Second, it can be used as a \emph{pointwise reranker} that takes as input an initial list of documents and reorders the list in descending order of $\Pr\nolimits_{\mathrm{tQL}}(Q \mid D, I; M)$.
Notably, since tQL estimates the probability of each query token given the document and the preceding query tokens, using tQL alone as a first-stage retriever would require jointly processing the query and each document in the collection through the language model, making it impractical for large collections.

\subsection{RM1-tQL and RM3-tQL}
\label{sec:rm-tql}

We first apply tQL as a component in estimating relevance models, building on the setup described in Section~\ref{sec:rm}. 
As such, to estimate $\Pr(w \mid R)$ using tQL, we can simply apply Equation~\ref{eq:tql} to estimate the second component of Equation~\ref{eq:RM1}:

\begin{equation}
    \PrRMoneTQL(w \mid R)
    = \sum_{D \in \FQ}
      \Pr(w \mid M_D)\,
      \frac{\PrtQL(Q \mid D, I; M)}
           {\sum_{D' \in \FQ}
            \PrtQL(Q \mid D', I; M)}.
    \label{eq:rm1-tql}
\end{equation}

Under this estimation of the relevance model, a key difference is that now $w$ and $Q$ are draws from two different language model distributions, rather than both being draws from $M_D$.  
We can simplify further, using Equation~\ref{eq:word_prob}:

\begin{equation}
    \PrRMoneTQL(w \mid R)
    = \sum_{D \in \FQ}
      \frac{\countof{w}{D}}{|D|}\,
      \frac{\PrtQL(Q \mid D, I; M)}
           {\sum_{D' \in \FQ}
            \PrtQL(Q \mid D', I; M)}.
    \label{eq:rm1-tql-expanded}
\end{equation}

RM3-tQL then interpolates the RM1-tQL estimate with the original query model as follows:

\begin{equation}
    \PrRMthreeTQL(w \mid R)
    = \lambda\,\frac{\countof{w}{Q}}{|Q|}
    + (1-\lambda)\,\PrRMoneTQL(w \mid R).
    \label{eq:rm3-tql}
\end{equation}

We note that transformer LMs can further be utilized to estimate $ \Pr(w \mid M_D)$; however, given our focus on the estimation of query likelihood, we leave this exploration for future work. 

\subsection{tQL-reranker}
\label{sec:tql-reranking}
In addition to its role in relevance models, tQL can also be utilized as a pointwise reranker.
As background, given an initial list of $k$ documents, $(D_1, D_2, \ldots, D_k)$, a reranker aims to reorder the list to maximize a metric of interest, such as nDCG~\citep{lin2022pretrained, lin2026project}.
With tQL, we can perform this reranking task using a \emph{pointwise} setup in which tQL independently produces a score $s_i$ for each $(Q, D_i)$ pair using Equation~\ref{eq:tql}:

\begin{equation}
    s_i = \PrtQL(Q \mid D_i, I; M).
    \label{eq:tQL-reranker}
\end{equation}

We then reorder the list of documents in descending order of $s_i$. 

\section{Experimental Setup}
\label{sec:setup}

Our experiments are focused on answering the following question:\ \emph{How effective is query likelihood when estimated with modern transformer LMs?}
To answer this question fairly, we seek to stay true to the original language modeling approaches to information retrieval, which were completely \emph{unsupervised}.
To this end, we make use of a ``pure'' transformer LM that has undergone only unsupervised next-token prediction on unstructured text, without subsequent mid-training or post-training stages that may introduce additional supervision.

We adopt the Gaggle family of fully open, decoder-only LMs developed as part of Project Greenhouse~\citep{lin2026project}. 
Gaggle was pre-trained \emph{from scratch} using a next-token prediction objective on a single pass over ClimbMix~\citep{diao2026nemotron}. 
We implement tQL using the 0.6B-parameter checkpoint (\texttt{gaggle-nanochat-0.6b}), paired with the following prompt:\footnote{\url{https://huggingface.co/castorini/gaggle-nanochat-0.6b-pretrained-climbmix-20261121}}  

\begin{quote}
\texttt{\{passage\}\\
I found the answer in this passage after searching for: \{query\}}
\end{quote}

We consider ten first-stage retrieval conditions, implemented with Anserini~\citep{yang2017anserini} via the Pyserini Python wrapper~\citep{Lin_etal_SIGIR2021_Pyserini}.
All RM1 and RM3 implementations use the top-50 documents from the initial retrieval as feedback and retain up to 200 feedback terms.  
For RM3, we assign a weight of $0.6$ to the original query model and $0.4$ to the feedback model. 
These parameters follow those from the original RM3 implementation~\citep{abdul2004umass}. 

\begin{itemize}[leftmargin=15pt]
    \item \textbf{QL} ranks documents by query likelihood using a Dirichlet-smoothed unigram document LM ($\mu=1000$) described by Equation~\ref{eq:query_likelihood_practice}. 
    This is implemented using the \texttt{-{}-qld} option in Pyserini.
    \item \textbf{QL + {RM1/RM3}} uses the top QL documents to estimate the classic RM1 and RM3 feedback models, then retrieves documents with QL using the expanded query.
    This is implemented using the \texttt{-{}--qld} and \texttt{-{}--rm3} flags in Pyserini.
    RM1 sets the original query weight to 0.
    As noted in Section~\ref{sec:rm}, this matches the original RM1 and RM3 implementations.  
    \item \textbf{BM25} ranks documents using BM25 scores ($k_1=0.9$, $b=0.4$). This is implemented using the \texttt{-{}-bm25} flag in Pyserini.
    \item \textbf{BM25 + {RM1/RM3}} uses the top BM25 documents to estimate the classic RM1 and RM3 feedback models described in Section~\ref{sec:rm}, then retrieves documents with BM25 using the expanded query. 
    This is implemented using the \texttt{-{}--bm25} and \texttt{-{}--rm3} flags in Pyserini. As noted above, RM1 sets the original query weight to 0. 
    \item \textbf{QL + {RM1/RM3-tQL}} follows the same procedure as QL + {RM1/RM3}, but estimates $\Pr(Q \mid D)$ using tQL (Equation~\ref{eq:tql}) to construct the relevance models in Equations~\ref{eq:rm1-tql} and \ref{eq:rm3-tql}.
    \item \textbf{BM25 + {RM1/RM3-tQL}} follows the same procedure as BM25 + {RM1/RM3}, but estimates $\Pr(Q \mid D)$ using tQL (Equation~\ref{eq:tql}) to construct the relevance models in Equations~\ref{eq:rm1-tql} and \ref{eq:rm3-tql}. 
\end{itemize}

We also consider the following reranker conditions, each applied to the top-100 documents from the first-stage retriever:
\begin{itemize}[leftmargin=15pt]
    \item \textbf{tQL-reranker} follows the setup described in Section~\ref{sec:tql-reranking}. 

    \item \textbf{gaggle-reranker-0.6b}~\citep{lin2026project} is a pointwise reranker fine-tuned from \texttt{gaggle-nanochat-0.6b} over the RLHN data mix~\citep{thakur-etal-2025-hard}. It serves as an ``upper bound'' on the pointwise reranking effectiveness that the same LM backbone can achieve when fine-tuned on large amounts of relevance data.
\end{itemize}

For evaluation, we follow standard practice and measure nDCG@10 on test collections from the TREC Deep Learning Tracks 2019--2023~\citep{Craswell_etal_TREC2019_DL_overview,Craswell_etal_TREC2020_DL_overview,Craswell_etal_TREC2021,Craswell_etal_TREC2022,Craswell_etal_TREC2023} (DL19--DL23 for short) and seven BEIR collections~\citep{Thakur_etal_NeurIPS2021}:\ TREC-COVID, TREC-News, Robust04, NFCorpus, SciFact, SCIDOCS, and FiQA. 
In our experiments, the documents and queries are truncated to 512 and 128 tokens, respectively, for both tQL-reranker and gaggle-reranker-0.6b. 

\section{Results}
\label{sec:results}
\begin{table*}[t!]
\centering
\begingroup
\providecommand{\tableformat}{\small}
\tableformat
\setlength{\tabcolsep}{2pt}
\begin{tabular*}{\linewidth}{@{}r@{\hspace{6pt}}l@{\extracolsep{\fill}\hspace{4pt}}rrrrrr@{}}
\toprule
 & First-stage & DL19 & DL20 & DL21 & DL22 & DL23 & Avg. \\
\midrule
\multicolumn{8}{@{}c@{}}{\textbf{Reranker: None}} \\
1 & QL & 0.470 & 0.460 & 0.421 & 0.251 & 0.238 & 0.368 \\
2 & QL + RM1 & 0.389 & 0.346 & 0.364 & 0.163 & 0.184 & 0.289 \\
3 & QL + RM3 & 0.467 & 0.469 & 0.433 & 0.223 & 0.221 & 0.363 \\
4 & BM25 & 0.506 & 0.480 & 0.446 & 0.269 & 0.263 & 0.393 \\
5 & BM25 + RM1 & 0.457 & 0.418 & 0.436 & 0.214 & 0.205 & 0.346 \\
6 & BM25 + RM3 & 0.513 & 0.494 & 0.456 & 0.264 & 0.267 & 0.399 \\
\dashedmidrule
7 & QL + RM1-tQL & 0.561 & 0.605 & 0.489 & 0.337 & 0.355 & 0.470 \\
8 & QL + RM3-tQL & 0.557 & 0.589 & 0.507 & 0.327 & 0.331 & 0.462 \\
9 & BM25 + RM1-tQL & 0.589 & 0.606 & 0.545 & 0.357 & 0.365 & 0.492 \\
10 & BM25 + RM3-tQL & 0.597 & 0.585 & 0.541 & 0.363 & 0.346 & 0.486 \\
\midrule
\multicolumn{8}{@{}c@{}}{\textbf{Reranker: tQL-reranker}} \\
11 & QL & 0.580 & 0.596 & 0.512 & 0.381 & 0.343 & 0.482 \\
12 & BM25 & 0.595 & 0.582 & 0.541 & 0.390 & 0.348 & 0.491 \\
\dashedmidrule
13 & QL + RM1-tQL & 0.580 & 0.643 & 0.514 & 0.374 & 0.368 & 0.496 \\
14 & QL + RM3-tQL & 0.588 & 0.623 & 0.518 & 0.393 & 0.364 & 0.497 \\
15 & BM25 + RM1-tQL & 0.595 & 0.641 & 0.558 & 0.392 & 0.392 & 0.516 \\
16 & BM25 + RM3-tQL & 0.615 & 0.615 & 0.554 & 0.400 & 0.359 & 0.509 \\
\midrule
\multicolumn{8}{@{}c@{}}{\textbf{Reranker: gaggle-reranker-0.6b}} \\
17 & QL & 0.746 & 0.724 & 0.690 & 0.511 & 0.452 & 0.624 \\
18 & BM25 & 0.760 & 0.707 & 0.709 & 0.523 & 0.470 & 0.634 \\
\dashedmidrule
19 & QL + RM1-tQL & 0.733 & 0.758 & 0.686 & 0.492 & 0.485 & 0.631 \\
20 & QL + RM3-tQL & 0.748 & 0.751 & 0.693 & 0.540 & 0.488 & 0.644 \\
21 & BM25 + RM1-tQL & 0.737 & 0.763 & 0.722 & 0.543 & 0.517 & 0.656 \\
22 & BM25 + RM3-tQL & 0.779 & 0.748 & 0.734 & 0.556 & 0.497 & 0.663 \\
\bottomrule
\end{tabular*}
\endgroup
\caption{Retrieval and reranking on TREC DL19--DL23. Scores are nDCG@10. QL uses Dirichlet smoothing ($\mu=1000$). RM1 and RM3 use up to 50 feedback documents and 200 feedback terms. The original query weight is 0 for RM1 and 0.6 for RM3. Each reranker scores the top-100 documents returned by its first stage.}
\label{tab:tql-dl}
\end{table*}

\begin{table*}[t!]
\centering
\begingroup
\providecommand{\tableformat}{\small}
\tableformat
\setlength{\tabcolsep}{1.3pt}
\begin{tabular*}{\linewidth}{@{}r@{\hspace{6pt}}l@{\extracolsep{\fill}\hspace{4pt}}rrrrrrrr@{}}
\toprule
 & First-stage & COVID & News & Robust & NFC & SciFact & SCID & FiQA & Avg. \\
\midrule
\multicolumn{10}{@{}c@{}}{\textbf{Reranker: None}} \\
1 & QL & 0.508 & 0.404 & 0.407 & 0.313 & 0.670 & 0.142 & 0.205 & 0.378 \\
2 & QL + RM1 & 0.561 & 0.389 & 0.316 & 0.324 & 0.556 & 0.107 & 0.081 & 0.333 \\
3 & QL + RM3 & 0.563 & 0.445 & 0.403 & 0.331 & 0.671 & 0.140 & 0.178 & 0.390 \\
4 & BM25 & 0.595 & 0.395 & 0.407 & 0.322 & 0.679 & 0.149 & 0.236 & 0.398 \\
5 & BM25 + RM1 & 0.640 & 0.366 & 0.320 & 0.322 & 0.517 & 0.109 & 0.087 & 0.337 \\
6 & BM25 + RM3 & 0.623 & 0.406 & 0.406 & 0.339 & 0.671 & 0.147 & 0.215 & 0.401 \\
\dashedmidrule
7 & QL + RM1-tQL & 0.701 & 0.501 & 0.479 & 0.379 & 0.729 & 0.166 & 0.297 & 0.465 \\
8 & QL + RM3-tQL & 0.705 & 0.517 & 0.507 & 0.364 & 0.744 & 0.173 & 0.305 & 0.474 \\
9 & BM25 + RM1-tQL & 0.697 & 0.494 & 0.483 & 0.380 & 0.737 & 0.171 & 0.323 & 0.469 \\
10 & BM25 + RM3-tQL & 0.721 & 0.500 & 0.517 & 0.369 & 0.751 & 0.176 & 0.333 & 0.481 \\
\midrule
\multicolumn{10}{@{}c@{}}{\textbf{Reranker: tQL-reranker}} \\
11 & QL & 0.762 & 0.476 & 0.504 & 0.360 & 0.750 & 0.186 & 0.377 & 0.488 \\
12 & BM25 & 0.739 & 0.459 & 0.489 & 0.361 & 0.750 & 0.187 & 0.390 & 0.482 \\
\dashedmidrule
13 & QL + RM1-tQL & 0.787 & 0.471 & 0.496 & 0.376 & 0.732 & 0.189 & 0.360 & 0.487 \\
14 & QL + RM3-tQL & 0.777 & 0.471 & 0.512 & 0.369 & 0.743 & 0.189 & 0.382 & 0.492 \\
15 & BM25 + RM1-tQL & 0.749 & 0.474 & 0.497 & 0.373 & 0.732 & 0.188 & 0.374 & 0.484 \\
16 & BM25 + RM3-tQL & 0.764 & 0.469 & 0.514 & 0.370 & 0.743 & 0.190 & 0.393 & 0.492 \\
\midrule
\multicolumn{10}{@{}c@{}}{\textbf{Reranker: gaggle-reranker-0.6b}} \\
17 & QL & 0.856 & 0.535 & 0.565 & 0.379 & 0.770 & 0.224 & 0.411 & 0.534 \\
18 & BM25 & 0.854 & 0.519 & 0.555 & 0.378 & 0.771 & 0.224 & 0.432 & 0.533 \\
\dashedmidrule
19 & QL + RM1-tQL & 0.866 & 0.560 & 0.564 & 0.403 & 0.765 & 0.223 & 0.385 & 0.538 \\
20 & QL + RM3-tQL & 0.864 & 0.552 & 0.579 & 0.396 & 0.771 & 0.228 & 0.412 & 0.543 \\
21 & BM25 + RM1-tQL & 0.856 & 0.548 & 0.571 & 0.400 & 0.767 & 0.226 & 0.405 & 0.539 \\
22 & BM25 + RM3-tQL & 0.870 & 0.532 & 0.580 & 0.395 & 0.773 & 0.228 & 0.436 & 0.545 \\
\bottomrule
\end{tabular*}
\endgroup
\caption{Retrieval and reranking on seven BEIR collections. Scores are nDCG@10. QL uses Dirichlet smoothing ($\mu=1000$). RM1 and RM3 use up to 50 feedback documents and 200 feedback terms. The original query weight is 0 for RM1 and 0.6 for RM3. Each reranker scores the top-100 documents returned by its first stage.}
\label{tab:tql-beir}
\end{table*}

Experimental results across TREC DL and BEIR are shown in Tables~\ref{tab:tql-dl} and \ref{tab:tql-beir}. 
In the BEIR table, COVID, News, Robust, NFC, and
SCID abbreviate TREC-COVID, TREC-News, Robust04, NFCorpus, and SCIDOCS, respectively. 

The key result, in support of our core research question, is that nearly three decades of advances in language modeling have indeed led to substantial improvements in query likelihood estimation. 
We now walk through our findings in more detail. 

\paragraph{BM25 appears to be more effective than QL.} 
Rows 1--6 focus on first-stage retrieval conditions using the original query likelihood approach from \cite{10.1145/290941.291008} (QL) and BM25, without tQL. 
On TREC DL, the results show that BM25 (row 4) is consistently more effective than QL (row 1), achieving higher nDCG@10 on all datasets.  
On BEIR, the results are closer, with QL demonstrating similar effectiveness on five of the seven datasets. 

When utilizing ``classic'' relevance models (rows 2--3 versus rows 5--6), the results show a similar trend, with BM25 + {RM1/RM3} being more effective than QL + {RM1/RM3}. 
Interestingly, as we discuss in Section~\ref{sec:rm}, BM25 is still more effective than QL even though it departs  from the original probabilistic derivation of relevance models. 

As we will discuss in more detail, when using tQL, BM25 generally remains more effective than QL on the TREC DL datasets, but the gap appears to close on BEIR.   

\paragraph{tQL substantially improves the estimation of RM1 and RM3.}
We next turn to evaluating tQL when integrated as a component for estimating relevance models.
These results are shown in rows 7--8 for QL, and 9--10 for BM25. These are intended to be contrasted with rows 2--3 and 5--6, respectively. 

Overall, the results show that RM1-tQL is much more effective than RM1. 
In particular, replacing BM25 feedback weights with tQL weights raises average nDCG@10 from 0.346 to 0.492 on TREC DL and from 0.337 to 0.469 on BEIR. 
We observe a similar pattern with QL, where the corresponding averages increase from 0.289 to 0.470 on TREC DL and from 0.333 to 0.465 on BEIR.

Interestingly, while RM1 hurts both BM25 and QL on average, RM1-tQL improves upon both first-stage retrievers on both benchmarks. 
Note that RM1 and RM1-tQL use the same feedback documents and the same term counts. The only difference is how much weight each document receives. 
This result shows that using tQL to estimate $\Pr(Q \mid D)$ more effectively weights each feedback document’s contribution to the expansion terms.

We observe the same pattern for RM3 in rows~8 and~10. 
With BM25, tQL weighting raises average nDCG@10 from 0.399 to 0.486 on TREC DL and from 0.401 to 0.481 on BEIR. 
With QL, the corresponding averages increase from 0.363 to 0.462 and from 0.390 to 0.474. 

\paragraph{With tQL, RM1 and RM3 differences (mostly) go away.}
The preceding results demonstrate that tQL can improve the effectiveness of RM1 and RM3.
However, they also highlight an interesting finding: While both the traditional QL model (row~2 versus row~3) and BM25 (row~5 versus row~6) are much less effective using RM1, this is not the case with tQL, which is similarly effective regardless of whether RM1 or RM3 is used.

It is worth reminding the reader that the core difference between RM1 and RM3 lies in the role of the original query: RM1 uses the relevance model $\Pr(w \mid R)$ directly and ``throws away'' the original query, whereas RM3 linearly interpolates it with the original query model $\Pr(w \mid M_Q)$~\citep{abdul2004umass}. 
As such, these results suggest that one benefit of interpolating RM1 with the original query model, as in RM3, may be to compensate for less effective estimates of $\Pr(Q \mid D)$.

\paragraph{tQL is an effective unsupervised pointwise reranker.}

The previous subsections establish that tQL is effective when used as a component for estimating relevance models. 
How does tQL perform in isolation as a pointwise reranker? 

To answer this, we begin by focusing on the comparison between row~11 and row~1, which corresponds to modern transformer LM query likelihood estimation (tQL-reranker) versus ``traditional'' unigram LM query likelihood estimation (QL).
As discussed in Section~\ref{sec:tql}, while traditional QL models can operate as first-stage retrievers, estimating $\Pr(Q \mid D)$ with tQL requires the language model to process the document and query tokens together for each query--document pair. 
This, in turn, makes it infeasible for tQL to serve as a first-stage retriever. 

The results show that tQL-reranker substantially improves upon QL, raising average nDCG@10 from 0.368 to 0.482 on TREC DL.
We observe similar gains on BEIR, where the corresponding averages improve from 0.378 to 0.488. 
The improved effectiveness of tQL-reranker compared to QL establishes that modern transformer LMs are much stronger estimators of $\Pr(Q \mid D)$.

On top of BM25, tQL-reranker demonstrates similar improvements (row~12 versus row~4), raising average nDCG@10 from 0.393 to 0.491 on TREC DL and from 0.398 to 0.482 on BEIR. 

Thanks to improvements in query likelihood estimation, these results highlight that purely pre-trained transformer LMs can serve as effective \emph{unsupervised} rerankers ``out of the box.''
However, it is not surprising to see that tQL-reranker is less effective than gaggle-reranker-0.6b (rows~17--18), which was fine-tuned using a large number of relevance labels. 

\paragraph{A fully unsupervised multi-stage tQL pipeline approaches the effectiveness of a supervised pointwise reranker.}

We next investigate whether a multi-stage pipeline consisting of relevance-based language modeling and query likelihood reranking can yield further gains. 
These results are shown in rows~13--16 in Tables~\ref{tab:tql-dl} and~\ref{tab:tql-beir}. 
In each case, we use tQL twice, first to weight the feedback documents when constructing the relevance model, and then to rerank the top-100 documents retrieved using the expanded query. 

Generally, tQL-reranker improves upon the corresponding RM1-tQL and RM3-tQL first-stage results. 
For example, reranking the top-100 documents returned by BM25 + RM1-tQL with tQL-reranker improves average nDCG@10 from 0.492 to 0.516 on TREC DL and from 0.469 to 0.484 on BEIR. 
Reranking the top-100 documents returned by BM25 + RM3-tQL with the same model improves average nDCG@10 from 0.486 to 0.509 on TREC DL and from 0.481 to 0.492 on BEIR.
We observe the same trend with QL as the first-stage retriever, with slightly larger gains in average nDCG@10 on TREC DL and BEIR. 

Compared with directly reranking QL or BM25 (without relevance models), the benefits are mixed. For QL, there is a boost in effectiveness on TREC DL, whereas effectiveness remains largely unchanged on BEIR. 
For BM25, the improvement appears to be more consistent.  
In particular, when compared with directly reranking BM25, the better of the two feedback variants yields a 2.5-point gain in nDCG@10 on TREC DL (0.491 to 0.516) and a 1.0-point gain on BEIR (0.482 to 0.492). 

Nonetheless, when comparing the best multi-stage BM25-based tQL pipeline (row 15 on TREC DL and row 16 on BEIR) to the de facto setup of BM25 followed by supervised pointwise reranking (row 18), we find that using transformer LMs pre-trained solely to predict the next token---i.e., without the use of \emph{any} relevance labels during training---can close over half of the effectiveness gap between BM25 (row 4) and this supervised pipeline on TREC DL (0.393 to 0.516 versus 0.634) and over two-thirds of the gap on BEIR (0.398 to 0.492 versus 0.533).

\paragraph{Language model size and backbone appear to make a limited difference.}
\begin{table*}[t!]
\centering
\begingroup
\providecommand{\tableformat}{\small}
\tableformat
\setlength{\tabcolsep}{2pt}
\newcommand{\tqlmetric}[1]{\makebox[3.4em][c]{#1}}
\begin{tabular}{@{}r@{\hspace{5pt}}l@{\hspace{6pt}}cc@{}p{1.3em}@{}cc@{}p{1.3em}@{}cc@{}}
\toprule
 & & \multicolumn{2}{@{}c@{}}{BM25 +} & & \multicolumn{2}{@{}c@{}}{BM25 +} & & \multicolumn{2}{@{}c@{}}{RM3-tQL +} \\
 & & \multicolumn{2}{@{}c@{}}{RM3-tQL} & & \multicolumn{2}{@{}c@{}}{tQL-reranker} & & \multicolumn{2}{@{}c@{}}{tQL-reranker} \\
\cmidrule(lr){3-4}\cmidrule(lr){6-7}\cmidrule(lr){9-10}
 & Backbone & \tqlmetric{DL} & \tqlmetric{BEIR} & & \tqlmetric{DL} & \tqlmetric{BEIR} & & \tqlmetric{DL} & \tqlmetric{BEIR} \\
\midrule
1 & \texttt{gaggle-nanochat-0.6b} & 0.486 & 0.481 &  & 0.491 & 0.482 &  & 0.509 & 0.492 \\
2 & \texttt{gaggle-nanochat-0.9b} & 0.484 & 0.484 &  & 0.491 & 0.491 &  & 0.508 & 0.498 \\
3 & \texttt{gaggle-nanochat-3.3b} & 0.485 & 0.491 &  & 0.503 & 0.496 &  & 0.519 & 0.507 \\
\midrule
4 & \texttt{gemma-4-E2B} & 0.487 & 0.491 &  & 0.513 & 0.501 &  & 0.534 & 0.511 \\
5 & \texttt{gemma-4-12B} & 0.495 & 0.487 &  & 0.506 & 0.486 &  & 0.522 & 0.493 \\
\midrule
6 & \texttt{Qwen3.5-0.8B-Base} & 0.493 & 0.481 &  & 0.500 & 0.476 &  & 0.517 & 0.483 \\
7 & \texttt{Qwen3.5-9B-Base} & 0.504 & 0.498 &  & 0.528 & 0.503 &  & 0.553 & 0.509 \\
\midrule
8 & \texttt{MiniCPM5-1B-Base} & 0.488 & 0.484 &  & 0.497 & 0.481 &  & 0.514 & 0.492 \\
9 & \texttt{MiniCPM5-2B-Base} & 0.484 & 0.494 &  & 0.507 & 0.499 &  & 0.528 & 0.507 \\
\bottomrule
\end{tabular}
\endgroup
\caption{Effect of backbone choice on BM25 retrieval with RM3-tQL, direct tQL reranking of the BM25 top-100, and tQL reranking of the RM3-tQL top-100.
The last condition uses the same backbone to weight feedback documents and rerank the retrieved documents.
Scores are average nDCG@10 on TREC DL19--DL23 and BEIR.}
\label{tab:tql-backbone-ablation}
\end{table*}

In the preceding experiments, we implement tQL with \texttt{gaggle-nanochat-0.6b}, which offers a practical language model size that can be run efficiently and does not require extensive resources. 
However, it is worth understanding how the language model size and backbone might influence the effectiveness of tQL. 

To explore this, we evaluate BM25 + RM3-tQL, BM25 + tQL-reranker, and RM3-tQL + tQL-reranker using open-weight backbones of varying sizes from three additional LM families: Gemma 4~\citep{team2026gemma}, Qwen3.5,\footnote{\url{https://qwen.ai/blog?id=qwen3.5}} and MiniCPM5~\citep{minicpm4}. 
It is worth emphasizing that although we use the ``base'' variants of Gemma 4, Qwen3.5, and MiniCPM5, we do not consider them ``pure'' next-token LMs, as we cannot independently verify that they were trained via next-token prediction on unstructured text without any additional supervision.\footnote{We note that neither of the Gemma 4 checkpoints we use explicitly includes ``base'' in its model name. However, given that each has a corresponding instruction-tuned variant denoted by the suffix \texttt{-it}, our best guess is that we are using the ``base'' variants.}

We utilize the same parameters outlined in Section~\ref{sec:setup}, namely, up to 50 feedback documents, up to 200 feedback terms, and an original query weight of 0.6 for RM3-tQL. 
For tQL-reranker, we rerank the top-100 documents returned by the corresponding first-stage retriever. We use the same prompt across all backbones. 
The results are shown in Table~\ref{tab:tql-backbone-ablation}.

Beginning with the results in the BM25 + RM3-tQL column, we find that for Gaggle, Gemma 4, and MiniCPM5, larger backbones are not consistently more effective than their smaller counterparts. 
This is not the case for Qwen3.5, however, which sees a boost in effectiveness across both TREC DL and BEIR when the model size increases. 
Furthermore, while we acknowledge that it is difficult to make broad claims \emph{across} LM families because of varying factors, it is worth highlighting that for RM3-tQL, effectiveness is relatively similar across the different backbones.

Moving on to the BM25 + tQL-reranker and RM3-tQL + tQL-reranker columns, the results show that---besides Gemma 4---there tends to be a much more consistent boost in effectiveness as the backbone size increases. 
In fact, this increased effectiveness in tQL-reranker translates to the multi-stage tQL pipeline (RM3-tQL + tQL-reranker), where larger tQL models can generally better take advantage of the improved candidate list returned by RM3-tQL. 

\section{Related Work}

\paragraph{Query likelihood with transformer LMs.}
Several studies have investigated query likelihood using transformer LMs, with much of the work focused on how it can be utilized for document reranking.
Early applications of query likelihood to document reranking include the work of \citet{nogueira-dos-santos-etal-2020-beyond}, \citet{10.1145/3471158.3472229}, and \citet{zhuang2021deep}, who used query generation models trained on query–document pairs to rerank candidate documents by the likelihood of generating the observed query given each document.
UPR~\citep{sachan2022improving} and subsequent work by \citet{zhuang2023open} then explored this idea in an unsupervised reranking setting, where pre-trained base models and instruction-tuned models are applied directly ``out of the box'' for estimating query likelihood. 

It is worth noting that, besides differences in the backbone LM and prompt, these methods all share the same estimation of query likelihood as tQL (Equation~\ref{eq:tql}). 
However, our work differs in two respects. 
First, whereas these studies used query generation models trained on labeled query--document pairs or existing open-weight backbones from third parties, we estimate query likelihood with a ``pure'' LM.
Second, our work goes beyond the document reranking setting---which has been the primary focus of modern-day query likelihood in previous work---and demonstrates that tQL can improve the effectiveness of relevance models. 

\paragraph{Modern approaches for estimating relevance models.}
Related work has also explored other applications of transformer LMs for estimating relevance models. 
PRF-\textsc{Umbrela}~\citep{jedidi2026systematic} and LLMF~\citep{otero2026llm} explored the idea of utilizing an LM relevance judge to select or weight  feedback documents for RM3. 
Other works like \cite{10.1145/3805712.3809889} and GRF~\citep{10.1145/3539618.3591992} explored estimating RM3-like models using feedback generated from language models in place of retrieved documents from a first-stage retriever. 
In our work, RM1-tQL and RM3-tQL follow the original relevance model formulations as they weight each retrieved feedback document according to its query likelihood, $\Pr(Q \mid D)$, using tQL.

\paragraph{Query and document generation with language models.}
At its core, tQL is estimating how likely a transformer LM is to ``generate'' the observed query given a document. 
Beyond the query likelihood approaches described above, generating queries with transformer LMs has been utilized across other areas of information retrieval.  
In fact, one of the first applications in information retrieval was doc2query~\citep{nogueira2019document,nogueira2019doc2query}, which trained a transformer LM to, given an input document, generate queries the document might answer. These queries would then be appended to the original documents prior to indexing as a form of document expansion. 
More recently, query generation has commonly been used as a method for creating synthetic query--document pairs for training downstream dense retrievers or neural rerankers~\citep{ma-etal-2021-zero, bonifacio2022inpars, saad-falcon-etal-2023-udapdr, daipromptagator, gwon2025study}.  

Another related area of research has focused on document generation with language models, which has been commonly used as a form of (generative) pseudo-relevance feedback~\citep{jedidi2026systematic}. 
At a high level, these methods, most prominently HyDE~\citep{gao-etal-2023-precise} and Query2doc~\citep{wang-etal-2023-query2doc}, prompt language models to generate hypothetical documents that ``look like'' a real document, and then use these hypothetical documents to reformulate the query for retrieval.

\section{Conclusion}

In this paper, we introduce tQL, a modern reinterpretation of the query likelihood framework proposed by \cite{10.1145/290941.291008} nearly three decades ago.
We apply tQL as a component in estimating relevance models (RM1-tQL and RM3-tQL) and as a pointwise reranker (tQL-reranker), two retrieval settings which require estimating query likelihood.
Across both settings, our results demonstrate that nearly three decades of advances in language modeling have indeed led to substantial improvements in query likelihood estimation.

While this paper focuses on the effectiveness of query likelihood
when estimated with modern transformer LMs, an interesting implication of our results is that by combining ``classic'' information retrieval
approaches with a modern transformer LM pre-trained via next-token prediction---\emph{and nothing else}---we can build an effective retrieval system in a completely \emph{unsupervised} manner.
In other words, a causal next-token prediction objective is sufficient to turn a language model into an effective component of a retrieval system when relevance is interpreted through the lens of query likelihood.
Even more surprising is that this can be achieved with a relatively small (0.6B-parameter) transformer LM pre-trained using modest computational resources~\citep{lin2026project}.

We hope our findings spark renewed interest in language modeling
approaches to information retrieval, especially as language models
continue to advance. 

\section*{Acknowledgments}

This research was supported in part by the Natural Sciences and Engineering Research Council (NSERC) of Canada.

\bibliography{main}
\bibliographystyle{plainnat}

\end{document}